\documentclass[prf,superscriptaddress,longbibliography,aps,floatfix,10pt,showkeys]{revtex4-1}

\usepackage{siunitx,overpic}
\usepackage{amsmath}
\usepackage{amssymb}
\usepackage{amsfonts}
\usepackage{mathrsfs}
\usepackage{mathtools}

\DeclareSIUnit\px{px}

\newcommand{\ve}[1]{\ensuremath{\mbox{\boldmath$ #1$}}}

\newcommand{\ma}[1]{\ensuremath{\mathbb{#1}}}

\usepackage{ragged2e}
\newcommand{\Kn}{\text{Kn}}
\newcommand{\rhog}{\varrho}
\newcommand{\maA}{\ma A_0}
\newcommand{\maB}{\ma B_0}

\usepackage{xcolor}

\begin{document}

\title{Translation-rotation coupling for a chiral particle in free-molecular flow}

\author{G. Sarnitsky}
\affiliation{Department of Mechanical Engineering, Chalmers University of Technology, Gothenburg, SE-41296 Sweden}

\author{K. Gustavsson}
\affiliation{Department of Physics, Gothenburg University, Gothenburg, SE-40530 Sweden}

\author{F. Candelier}
\affiliation{Aix-Marseille Univ.,  CNRS, IUSTI, Marseille, France}

\author {G. Voth}
\affiliation{Department of Physics, Wesleyan University, Middletown, CT 06459, USA}

\author{B. Mehlig}
\affiliation{Department of Physics, Gothenburg University, Gothenburg, SE-40530 Sweden}

\date{\today}

\begin{abstract}  
Chiral particles tend to rotate as they translate through a fluid. This is well understood in hydrodynamics, where it is known that chirality gives rise to translation-rotation coupling. 
Here we discuss how particle shape affects this coupling in free-molecular flow  using the simplest chiral particle 
as an example: Lord Kelvin's isotropic helicoid. We explore similarities and differences between hydrodynamic and free-molecular flow, and discuss possible consequences of chirality for particle dynamics in rarefied gases. 
\end{abstract}


\maketitle

\section{Introduction}  
Particle shape affects how small particles move in a fluid \cite{happel1983low,cox1965steady,kim2005microhydrodynamics,gonzalez2004dynamics,fries2017angular,sundberg2026fluid}. Chiral particles, in particular, 
exhibit translation-rotation coupling in the Stokes limit: a propeller settling in a quiescent fluid starts to rotate, and the resulting trajectories can be quite complex~\cite{witten2020review}.  
Recent work analysed how the point-group symmetry of the particle shape affects the settling velocity in a quiescent fluid in the Stokes limit, by considering 
 helical ribbons \cite{huseby2025helical,huseby2026bifurcations},
curved fibres~\cite{candelier2025torques}, and bent disks \cite{miara2024dynamics}.  

The isotropic helicoid \cite{kelvin1871hydrokinetic,collins2021lord} serves as a fundamental example for how shape symmetries dictate particle motion in a fluid. Kelvin~\cite{kelvin1871hydrokinetic} used symmetry arguments derived from Euler's equations for inviscid flow to show that such particles---with enough discrete rotation but without reflection symmetries---are isotropic  yet chiral: they exhibit isotropic translation-rotation coupling, sharing the property of a spherical particle (isotropy) 
and a propeller (chirality).
Kelvin's reasoning exemplifies the power of symmetry considerations for coupling coefficients, used frequently in quantum mechanics \cite{wigner1959group}:
since there is no symmetry that constrains the isotropic helicoid to have zero  translation-rotation coupling,  one expects the coupling to be non-zero. \citet{collins2021lord} computed the coupling explicitly for isotropic helicoids constructed from a chiral arrangement of  non-chiral vanes  in the Stokes limit, and found non-zero coupling,  in keeping with the symmetry arguments. They concluded that the coupling is determined by hydrodynamic interactions between the vanes (an idealised isotropic helicoid made out of independent vanes has zero coupling). Sundberg {\em et~al.}~\cite{sundberg2026fluid} extended the results to small but non-zero particle Reynolds numbers. 

\begin{figure}[b]
\begin{overpic}[width=5.5cm]{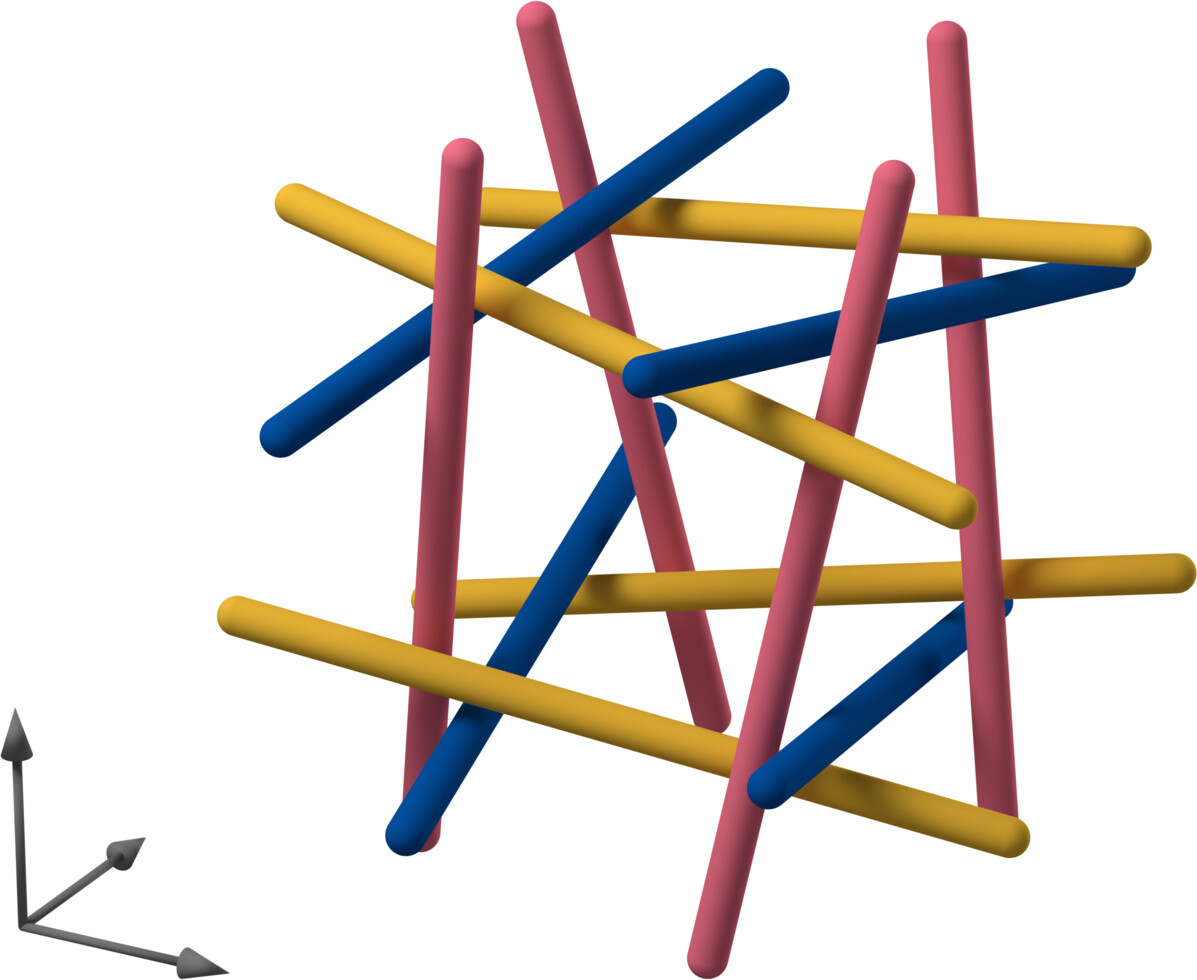}
\put(24.6,-0.5){\makebox(0,0){$\ve e_1$}}
\put(15.8,14.0){\makebox(0,0){$\ve e_2$}}
\put(1.4,27.3){\makebox(0,0){$\ve e_3$}}
\end{overpic}
\caption{\label{fig:1} Mikado-stick model for an isotropic helicoid. The particle consists of 12 slender tilted rods arranged into three sets corresponding to three orthogonal four-fold rotation axes. There are no reflection symmetries, so the aggregate particle has chiral octahedral \cite{collins2021lord} shape symmetry. The precise particle geometry is defined in Appendix~\ref{app:A}. 
Also shown are the body-fixed basis vectors $\ve e_j$. }
\end{figure}
Here we determine the translation-rotation coupling for an isotropic helicoid (Fig.~\ref{fig:1}) in free-molecular flow,  where the particle size is much smaller than the mean free path of the gas. 
\citet{dietler2020chirality} computed force and torque on helical particles made out of wire, using a force model that corresponds to free-molecular flow in the 
limit of small Mach number, where the particle velocity is much smaller than the sound speed of the gas. They concluded that the translation-rotation coupling vanishes. Their argument neglects, however, that different parts of the particle shadow the molecular flow from each other. Could shadowing explain that the particle does in fact couple translation and rotation in the limit of free-molecular flow? In other words, does shadowing in free-molecular flow play the same role as hydrodynamic interactions in Stokes flow?

For convex particles, shadowing does not occur. For non-spherical particles with convex shapes and fore-aft symmetry, forces and torques have been computed for free molecular flow \cite{dahneke1973slip_II,beijeren1980kinetic_II,dorfman1986kinetic,livi2022drag,halbritter1974torque}.   \citet{chan1981free} used Monte-Carlo simulations to compute the drag on a straight chain of touching spheres in free-molecular flow at small Mach numbers, for specular and for diffuse reflections. Since this particle is not convex, they accounted for shadowing and multiple reflections, and found that, compared with independent spheres, these effects reduce the drag by more than 40\% when the chain moves along its axis, but change it only slightly when it moves perpendicular to it.

In laboratory experiments, the drag on non-convex aggregates in rarefied gas flow was measured for aggregates of spheres~\cite{cheng1988drag}, for aggregates of rods at Kn $\lesssim 0.1$ \cite{schneider2021drag} (see their Fig.~4), and Capelo {\em et al.} \cite{capelo2019observation} observed a reduced drag in clusters of unconnected spheres.
The free-molecular flow limit is hard to achieve in laboratory experiments.

Polarisation measurements show that oblong yet irregularly shaped dust grains in the interstellar medium may  align \cite{das2016alignment,hoang2018alignment,reissl2023mechanical}, and the translation-rotation coupling for complex-shaped particles plays an important role in this process. \citet{hoang2018alignment} considered the limit of large Mach numbers. They found that multiple reflections change torque magnitudes by up to a factor of two for some shapes.
The numerical method of \citet{das2016alignment} accounts for shadowing and multiple reflections, and they found that alignment depends sensitively upon  particle shape, both for small and large Mach numbers.
More recently, \citet{reissl2023mechanical} used Monte-Carlo simulations to compute torques on an ensemble of fractal aggregates of spheres in free-molecular flow, for small and large Mach numbers, and analysed the resulting angular dynamics statistically. Their method accounts for shadowing but appears to neglect multiple reflections.

In satellite aerodynamics, a standard approximation is the so-called panel method, neglecting that a molecule may hit the body several times, and that parts of the body may shadow other parts \cite{mostaza2014spacecraft}. For non-convex shapes this may cause errors in the large-Ma drag force of up to 25\% \cite{satellite2024optimization}.

Here we show that the translation-rotation coupling for an isotropic helicoid in free-molecular flow at small Mach numbers is a consequence of shadowing and multiple reflections of the incoming molecules.
We find that 
the coupling depends sensitively on the shape of the particle, 
on the boundary conditions for molecular reflections, and on the number of reflections considered. The linear coupling is non-zero and isotropic, but it becomes anisotropic to third order in the particle speed, unlike the near-viscous limit. Our results imply that  shadowing and multiple reflections can make a qualitative difference for the translation-rotation coupling experienced by non-convex aggregates in free-molecular flow at least at small Mach numbers.

\section{Background}
To begin with, we summarise known similarities and differences between the forces on small particles in Stokes flow and in free-molecular flow at small Mach numbers. In hydrodynamics, the Stokes drag \cite{stokes1851effect} on a spherical particle of radius $b$ moving with velocity $\ve v$ through a fluid at rest reads
\begin{equation}
\label{eq:stokes}
    \ve F_{\rm Stokes} = - 6\pi \varrho \nu b  \ve v.
\end{equation}
Here $\varrho$ is the mass density of the fluid and $\nu$ its kinematic viscosity. The Stokes approximation requires a small particle Reynolds number, $\mathrm{Re_p} = v b / \nu \ll 1$ (small particle speed $v = |\ve v|$). Equation (\ref{eq:stokes}) also requires particles much larger than the mean free path $\lambda$ (small
 Knudsen number, $\mathrm{Kn} = \lambda / b \ll 1$). In the opposite limit of free-molecular flow (Kn $\to\infty$), the drag is~\cite{epstein1924resistance}
\begin{equation} \label{eq:epstein}
    \ve F_{\rm Epstein} = -
    \mathscr{C}
    c_{\rm s}
    \rhog  b^2 \ve v,
\end{equation}
with sound speed $c_\text{s}$ and gas-mass density $\rhog$. The constant $\mathscr{C}$ is given below. Equation~(\ref{eq:epstein}) assumes that the particle speed $v$ is much smaller than the sound speed~$c_{\rm s}$ (small Mach number,  ${\rm Ma} = v/c_{\rm s} \ll 1$). Since $\nu \sim \lambda c_{\rm s}$, one sees that $F_{\rm Stokes} \sim \Kn \, F_{\rm Epstein}$. The factor $\Kn = \lambda / b$ reflects how the two forces scale with the partical size $b$. While Stokes drag is proportional to  $b$, Epstein drag is proportional to the cross-sectional area of the particle,  $\pi b^2$. This difference disappears at large speeds. In free-molecular flow at large ${\rm Ma}$, as in hydrodynamics at large $\mathrm{Re_p}$, the drag is proportional to the cross-sectional area and quadratic in particle speed.

Unlike the drag, the lift force on a sphere rotating with angular velocity $\ve\omega$ depends on the size of the particle in the same way in the two limits. At small $\mathrm{Re_p}$ it is the Rubinow-Keller force $\ve F_{\rm RK} = \pi \varrho b^3 \ve \omega \times \ve v$~\cite{rubinow1961transverse, borg2003force}, while in free-molecular flow it is $\ve F_{{\rm Kn}\to\infty} = -\frac{2}{3} \pi \alpha \rhog b^3 \ve \omega \times \ve v$, where $\alpha$ is the accommodation coefficient~\cite{wang1972free, borg2003force} parameterising the gas-surface boundary conditions (specular vs. diffuse reflections of the gas molecules on the particle surface).
Neither the viscosity nor the mean free path enters, so that the two forces differ only by a numerical factor, and by their sign.

The correspondences summarised above concern spherical particles. Here we go further by analysing the interactions between different parts of a non-convex particle, the isotropic helicoid shown in Fig.~\ref{fig:1}. We show that shadowing and multiple reflections in free-molecular flow play a role analogous to that of hydrodynamic interactions in Stokes flow.

\section{Formulation of the problem}
The isotropic helicoid  shown in Fig.~\ref{fig:1} is a non-convex particle. It is made out of 12 slender rods of diameter $2b$ and length $2a$ (Appendix~\ref{app:A}), arranged so that the particle has chiral octahedral symmetry \cite{collins2021lord}: it has three rotation axes with C$_4$ symmetry, four C$_3$-axes, and six C$_2$-axes, but no reflection symmetry. We consider the free-molecular regime: the particle moves with velocity $\ve v$ through a gas that is at rest far from the particle, at temperature $T$ and pressure $p$. To determine the translation-rotation coupling, we expand the force $\ve F$ and the torque $\ve T$ acting on the helicoid in powers of its speed $v = |\ve v|$. To lowest order in~$v$ (assuming $\mathrm{Ma} \ll 1$), and for zero angular velocity, force and torque are given by $\ve F = - \ma A \ve v$ and $\ve T = - \ma B \ve v$, with resistance tensors $\ma A$ and $\ma B$. The $3\times 3$ tensor $\ma B$ describes the translation-rotation coupling.

The infinitesimal force  $\mathrm{d} \ve f$ that acts upon a surface element ${\rm d}S$ with outward normal $\ve n$ of a convex particle moving with velocity $\ve v$ through a gas at rest at large Kn is given in Refs.~\cite{schaaf1961flow, kogan1969rarefied}. We assume that the surface of the particle reflects molecules according to Maxwell's model~\cite{maxwell1879stresses} with  accommodation coefficient $\alpha$ ($\alpha = 0$ for fully specular and $\alpha = 1$ for fully diffuse reflections), and that it has the same temperature $T$ as the gas. Then, denoting $\sigma_{\rm v}^2 = k_{\rm B}T/m = p / \rhog$, the expression for $\mathrm{d} \ve f$ reads
\begin{subequations} \label{eq:dfs}
\begin{align}
    \mathrm{d} \ve f
    &= - \rhog \sigma_{\rm v}^2 \, \mathrm{d} S 
    \Bigl[ \Bigl( (2 - \alpha) \chi_2 + \alpha \sqrt{\frac{\pi}{2}} \chi_1 \Bigr) \ve n + \alpha \chi_1 \frac{\ve v - (\ve v \cdot \ve n) \ve n}{\sigma_\mathrm{v}} \Bigr],  \\
    \chi_1 &= \frac{u}{2} \Bigl( 1 + \operatorname{erf} \frac{u}{\sqrt{2}} \Bigr) + \frac{e^{-u^2/2}}{\sqrt{2\pi}},
    \qquad u = \frac{\ve v \cdot \ve n}{\sigma_\mathrm{v}}, \\
    \chi_2 &= \frac{1 + u^2}{2} \Bigl( 1 + \operatorname{erf} \frac{u}{\sqrt{2}} \Bigr) + \frac{u\, e^{-u^2/2}}{\sqrt{2\pi}}.
\end{align}
\end{subequations}
The force on a convex body is obtained by integrating $\mathrm{d} \ve f$ over its surface. The helicoid is made of cylinders with two hemispherical caps (Appendix~\ref{app:A}), so we need this force for a sphere  and for a cylinder. We calculate force expansions in $v/\sigma_\mathrm{v} = \sqrt{\gamma}\, \mathrm{Ma}$, where $\gamma$ is the adiabatic index. For a sphere of radius $b$, up to third order in $v$,
\begin{equation}\label{eq:F:sphere:3}
    \ve F_\mathrm{sph}
    = - \frac{8}{3} \sqrt{2\pi}\, \rhog \sigma_\mathrm{v} b^2
    \Bigl[ 1 + \frac{\pi}{8} \alpha + \frac{v^2}{10 \sigma_\mathrm{v}^2} + \ldots \Bigr] \ve v.
\end{equation}
The term linear in $v$ is Eq.~\eqref{eq:epstein} with $\mathscr{C}= \frac{8}{3} (1 + \tfrac{\pi}{8} \alpha) \sqrt{\frac{2 \pi}{\gamma}}$. For the side surface of a cylinder of diameter $2b$ and length $2a$, up to third order~in~$v$,
\begin{equation}\label{eq:F:cylinder:3}
    \ve F_\mathrm{cyl}
    = - 4 \sqrt{2\pi}\, \rhog \sigma_\mathrm{v} a b 
     \Bigl\{ \Bigl[ 1 + \frac{\pi - 2}{8} \alpha + \frac{4 - \alpha}{32} \frac{\ve v \cdot \ma P_\perp \ve v}{\sigma_\mathrm{v}^2} + \ldots \Bigr] \ma P_\perp \ve v 
    + \alpha \Bigl[ \frac{1}{2} + \frac{\ve v \cdot \ma P_\perp \ve v}{8 \sigma_\mathrm{v}^2} + \ldots \Bigr] \ma P_\parallel \ve v \Bigr\},
\end{equation}
where $\ma P_\perp =\ma I - \ve t \ve t^{\sf T}$, $\ma P_\parallel = \ve t \ve t^{\sf T}$, $\ma I$ is the identity tensor, and $ \ve t$ is the unit vector along the symmetry axis of the cylinder. The force acting on an isolated rod of the helicoid is given by the sum of Eqs.~\eqref{eq:F:sphere:3} and~\eqref{eq:F:cylinder:3},
\begin{equation} \label{eq:F:rod}
    \ve F_\mathrm{rod} = \ve F_\mathrm{cyl} + \ve F_\mathrm{sph}.
\end{equation}
The linear terms of~\eqref{eq:F:sphere:3} and~\eqref{eq:F:cylinder:3} were obtained in Ref.~\cite{epstein1924resistance} for the sphere, and by \citet{dahneke1973slip_II} for the sphere and the cylinder. Closed-form expressions valid for arbitrary values of $v$ are given in Ref.~\cite{schaaf1959mechanics}.

\begin{figure*}[t]
\begin{overpic}[width=\textwidth]{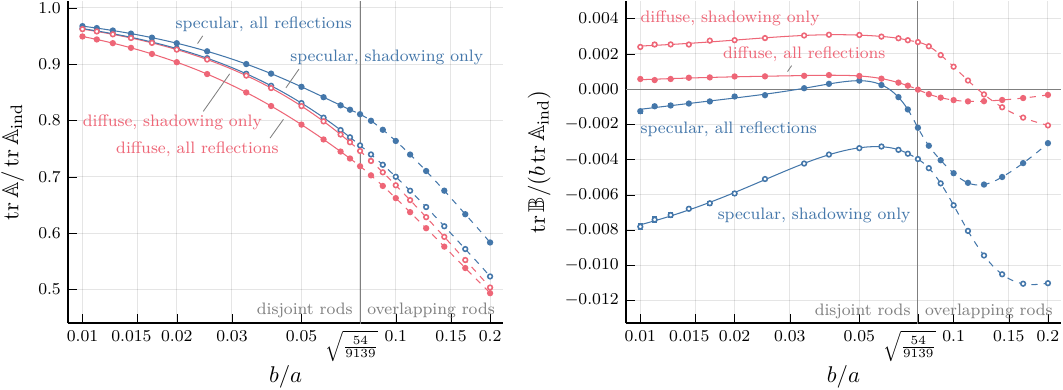}
  \put(46.4,35.3){\makebox(0,0)[rt]{(a)}}
  \put(98.9,35.3){\makebox(0,0)[rt]{(b)}}
\end{overpic}
\caption{\label{fig:2} 
(a)  Trace of the drag tensor $\ma A$  for the 12-rod isotropic helicoid from Fig.~\ref{fig:1} for different rod aspect ratios $b/a$, at fixed rod length $2a$.  Shown are Monte-Carlo results for specular (blue) and diffuse (red) reflections. ``Shadowing only'' (empty markers) accounts for a single reflection per molecule; ``all reflections'' (filled markers) follows each molecule for up to 1024 reflections.
All  results  are normalised by the drag tensor $\ma A_\mathrm{ind}$ [see Eq.~~\eqref{eq:A_ind}] neglecting interactions between the rods.
For $b/a < \sqrt{54/9139}$ the rods are disjoint, and solid lines show polynomial fits to the numerical results (Appendix~\ref{app:B}). Above this threshold the rods overlap; dashed lines are cubic-spline interpolations.
(b) Same as (a) but for the translation-rotation coupling tensor $\ma B$.
}
\end{figure*}

\section{Results} 
We first discuss force and torque on the isotropic helicoid neglecting shadowing and multiple reflections.
In this case we can treat the 12 rods in Fig.~\ref{fig:1}   as independent, and obtain the force on the isotropic helicoid by summing~\eqref{eq:F:rod} over the rods. To first order in Ma, we find:
\begin{subequations}
\begin{gather}
 \ve F_\mathrm{ind}^{(1)} = - \ma A_\mathrm{ind} \ve v\,,
 \qquad \ve  T_{\rm ind}^{(1)} = 0, \label{eq:fhel} \\
 \ma A_\mathrm{ind} = 32\sqrt{{2\pi}}\sigma_\text{v} \rhog (ab+b^2) (1+\tfrac{\pi}{8}\alpha) \ma I. \label{eq:A_ind}
\end{gather}
\end{subequations}
The force is independent of the particle orientation to that order in Ma, the $\alpha$-dependence is the same as for the  sphere, and the torque vanishes to order~Ma.
In other words, the helicoid is indeed isotropic in free-molecular flow, but the translation-rotation coupling $\ma B$ vanishes if one simply adds up the contributions of the rods, as found by Dietler {\em et al.} \cite{dietler2020chirality}.  This is analogous to what happens in the Stokes limit, where the translation-rotation coupling vanishes when one neglects hydrodynamic interactions between the vanes. The argument is the same: 
according to Eq.~(\ref{eq:F:cylinder:3}), the translation-rotation coupling for independent rods is determined by the quantities
$\sum_{m=1}^{12}( \ve r_m \times \ma P^{(m)}_{\perp})$ and
$\sum_{m=1}^{12}( \ve r_m \times \ma P^{(m)}_{\parallel})$.
Here $\ve r_m$ is the vector from the centre of the helicoid to the centre of  rod $m$. The matrix $\ve r \times \ma P$ has elements $\varepsilon_{ijk} r_j P_{km}$, where $\varepsilon_{ijk}$ is the Levi-Civita symbol and repeated indices imply summation.
Since $\ma P_\perp$ and~$\ma P_\parallel$ are symmetric and $\varepsilon_{ijk}$ is antisymmetric, the traces of $\ve r \times \ma P_\perp$ and $\ve r \times \ma P_\parallel$ vanish, and therefore $\operatorname{tr} \ma B=0$. Isotropy requires that
$\ma B$ is proportional to~$\ma I$. Taken together, these two properties mean that the translation-rotation coupling vanishes~\cite{collins2021lord, dietler2020chirality}, for any value of $\alpha$.

So far these conclusions are analogous to findings of Ref.~\cite{collins2021lord} in the Stokes limit. Expanding further, we obtain higher-order Ma contributions to force and torque. We find that the Ma$^2$-contributions to force and torque vanish. This is consistent with the results  of Ref.~\cite{sundberg2026fluid} in the near-viscous limit, where the $v^2$-contributions are zero for the isotropic helicoid to order $\mathrm{Re_p}$. To order Ma$^3$, by contrast, isotropy is broken. The third-order contributions to force and torque are 
\begin{widetext}
\begin{subequations}
\label{eq:order3}
\begin{align}
\label{eq:fhel3}
    \ve F_\mathrm{ind}^{(3)}
    &= - 4\sqrt{2 \pi} \frac{\rhog}{\sigma_\mathrm{v}} a b
    \biggl[ \frac{4}{5} \biggl(1 + \frac{b}{a} \biggr) v^2 \ve v 
    + \frac{1079}{14440} \biggl(1 - \frac{5}{4} \alpha \biggr) \Bigl( 5 \sum_{j=1}^3 v_j^3 \ve e_j - 3 v^2 \ve v \Bigr) \biggr], \\\label{eq:Tind}
    \ve T_{\rm ind}^{(3)}
    &= - 4 \sqrt{2\pi} \frac{\rhog}{\sigma_\mathrm{v}} a^2 b
    \frac{315}{1444\sqrt{38}} \biggl(1 - \frac{5}{4} \alpha \biggr)
    \Bigl( 5 \sum_{j=1}^3 v_j^3 \ve e_j - 3 v^2 \ve v \Bigr).
\end{align}
\end{subequations}
\end{widetext}
Here $\ve e_j$ are basis vectors of a body-fixed coordinate system (Fig.~\ref{fig:1}), and $v_j = \ve v \cdot \ve e_j$ are the velocity components in this basis. Eq.~(\ref{eq:order3}) shows that
the magnitude of the force changes as one rotates $\ve v$, that the translation-rotation coupling does not vanish to that order and that the coupling is anisotropic. This is different from the near-viscous limit, where the $v^3$-contributions to force and torque are isotropic for an isotropic helicoid~\cite{sundberg2026fluid}.

Up to now we neglected any interactions between the rods. In the Stokes limit, non-zero translation-rotation coupling is caused by hydrodynamic interactions between different parts of the non-convex particle \cite{collins2021lord}. We expect that shadowing in free-molecular flow plays a similar role as hydrodynamic interactions in Stokes flow.

To investigate the effect of shadowing and multiple reflections, we computed force and the torque on the helicoid with our open-source registered Julia package \texttt{GBGKnudsenGas.jl}~\cite{sarnitsky2026knudsen}. This package samples gas molecules from a Maxwell distribution, traces the path of each molecule through its collisions with the helicoid surface, and averages the momentum and angular momentum transferred to the particle to obtain the force and the torque. The tensors $\ma A$ and $\ma B$ are computed as the exact derivatives of force and torque with respect to the helicoid velocity at $\ve v = 0$, by differentiating the Maxwell distribution analytically rather than by finite differences. Retaining only the first collision of each incoming molecule accounts for shadowing, but neglects the effect of multiple reflections. Below we discuss the results both for single and for multiple reflections.

Figure~\ref{fig:2}(a) shows the numerical results for $\operatorname{tr} \ma A$ as a function of the aspect ratio $b/a$ of the helicoid rods; the aspect ratio is varied by changing the rod radius $b$ at fixed rod length $2a$. For thin rods, $b/a \to 0$, the drag approaches that of independent rods, $\operatorname{tr} \ma A_\mathrm{ind}$. In all cases, interactions decrease the drag, and more so for larger aspect ratios $b/a$ (thicker rods). With shadowing only, the relative reduction is almost independent of whether the reflections are specular or diffuse. For specular reflections, multiple reflections increase the drag compared with shadowing only; for diffuse reflections, they decrease it slightly. The reduction is largest at the largest aspect ratio considered, $b/a = 0.2$, where it is between 40\% and~50\%.

Figure~\ref{fig:2}(b) shows that shadowing and multiple reflections cause a non-zero translation-rotation coupling, indicating that shadowing and multiple reflections in free-molecular flow are analogous to hydrodynamic interactions in viscous flow. The details revealed by Fig.~\ref{fig:2}(b) are, however, intricate. The sign of the coupling depends on the reflection law and on the geometry of the helicoid. For small $b/a$ (thin rods), the coupling is positive for diffuse but negative for specular reflection. When all reflections are included, the coupling changes sign at $b/a \approx 0.032$ and $b/a \approx 0.062$ for specular reflection, and at $b/a \approx 0.0762$ for diffuse reflection. Once the helicoid rods start to overlap ($b/a > \sqrt{54/9139} \approx 0.0769$), and up to the end of the studied range, $b/a = 0.2$, the coupling with all reflections is negative for both reflection laws.

Symmetry requires that the linear couplings $\ma A$ and $\ma B$
are isotropic (Appendix~\ref{app:C}).  We quantify statistical deviations from isotropy in the Monte-Carlo results in Appendix \ref{app:D}. Overall the  statistical errors are small, but they increase for more tenuous helicoids made out of more slender rods. The numerical results in Appendix \ref{app:D} also show that the statistical errors of $\ma B$ are larger than for~$\ma A$, when measured relative to $b \operatorname{tr}\ma A_{\rm ind}$ and
$\operatorname{tr}\ma A_{\rm ind}$, respectively.

\section{Discussion} 
The coupling tensors $\ma A$ and $\ma B$
parameterise the linear relation between force/torque and particle velocity
 in free-molecular flow at small Mach numbers.
In analogy with the near-viscous limit, the translation-rotation coupling $\ma B$ vanishes if one neglects interactions between the rods \cite{collins2021lord,dietler2020chirality}. 
But since the particle shown in Fig.~\ref{fig:1} is not convex,  effective interactions between
the different rods arise from multiple reflections of an incoming molecule. Considering only one reflection accounts for shadowing. As in the near-viscous limit, we found here that such effective interactions cause non-zero translation-rotation coupling as observed in the near-viscous limit \cite{sundberg2026fluid}, and predicted for inviscid flow by Kelvin~\cite{kelvin1871hydrokinetic}.

A key difference between the near-viscous limit and free-molecular flow arises at higher order in the particle speed, already in the non-interacting limit. Eqs.~(\ref{eq:order3}) show
that the third-order response
is anisotropic in free-molecular flow.
In the near-viscous limit, by contrast,  Sundberg {\em et al.}~\cite{sundberg2026fluid} showed for the octahedral isotropic helicoid that the $v^3$-contributions to force and torque are isotropic. In this limit, the coefficients of the third-order terms are determined
by the resistance tensors $\ma A$ and $\ma B$ which are isotropic. In general, however, the third-order contributions are determined by a rank-$4$ tensor.
In Appendix~\ref{app:C} we show that neither chiral octahedral nor chiral tetrahedral symmetry is  sufficient to make these rank-four  tensors isotropic
(while the higher symmetry of a chiral icosahedron does ensure their isotropy).
Anisotropic force contributions imply that the force is not parallel to
the particle velocity, causing settling particles to drift.
However, since such effects result from the third-order contributions, they are negligible unless the Mach number is large. 

Our Monte-Carlo simulations show that  
the contribution of internal reflections is quite intricate, affecting not only the magnitude but even the sign of the translation-rotation coupling.  The sign depends not only on particle geometry (the rod  aspect ratio $b/a$), but also on the reflection boundary conditions (diffuse versus specular). In particular, Eq.~(\ref{eq:Tind}) shows that the third-order translation-rotation coupling for independent rods vanishes for $\alpha=4/5$. The general conclusion is that multiple reflections can
reduce the drag significantly (by as much as 50\%), and that  they give  rise to non-zero translation-rotation coupling, resulting in qualitative and quantitative differences to the resistance tensors.

The contributions of shadowing and multiple reflections to $\ma B$, however,  are fairly small when compared with 
$b \operatorname{tr} \ma A_{\rm ind}$ [Fig.~\ref{fig:2}(b)]. For the isotropic helicoid, it may therefore be the case that the third-order contribution dominates at larger values of Ma. 
An open question is how to optimise shape for maximal translation-rotation coupling, for instance by maximising the steady angular velocity under steady translation.

The dynamics of irregularly shaped, possibly chiral particles is of interest for a range of scientific and engineering contexts. 
Astrophysical applications are the alignment of irregularly shaped interstellar dust grains \cite{das2016alignment,hoang2018alignment,reissl2023mechanical}. This effect is stronger at larger Ma, but can also occur at small Ma where it results from an interplay between rapid precession in the interstellar magnetic field and gas-flow torques. A distinct but related problem is
the coupled translational and rotational dynamics of fractal aggregates. 
In the future we intend to use our Monte-Carlo program    to quantify the fraction of particles that align with gravity, and how this fraction depends on the fractal dimension as well as on the gas-surface boundary conditions. In the hydrodynamic Stokes limit, the alignment of irregular settling particles has recently been studied in Refs.~\cite{gonzalez2004dynamics,witten2020review,candelier2025torques,huseby2025helical}. Much less is known about the corresponding dynamics in the free-molecular flow limit.

Small aggregates of dust grains in circumstellar accretion disks move through the gas in the free-molecular flow limit. 
Aggregates with irregular shapes tend to couple translation and rotation.
From Ref.~\cite{wilkinson2008stokes}, we estimate $c_{\rm s} = 670$ m/s for the parameters considered there. If we assume $v \sim 0.1$ m/s 
we have Ma $\sim 10^{-4}$. Keeping only terms linear in $v$  is well justified for these values.
For a  particle rotating with angular velocity $\ve \omega$,
the torque is given 
by $\ve T = -\ma B \ve v -\ma C \ve \omega$, with rotational resistance tensor $\ma C$. Instantaneous torque-free steady-state rotation occurs at the angular velocity
$ \ve \omega_v = -\ma C^{-1}\ma B \ve v
$.  For geometrically similar particles with fixed mass density and for a given speed $v$, 
the rotation rate therefore scales as $\omega_v \propto a^{-1}$ as a function of particle size. Equipartition implies that the thermal rotation rate scales as
$\omega_{\rm th} \propto a^{-5/2}$. As a consequence, the angular velocity induced by translation-rotation coupling dominates the thermal rotation rate for large enough aggregates,
$\omega_v/\omega_{\rm th} \propto a^{3/2}$.
This scaling suggests that larger particles are more likely to rotate faster than their thermal rotation rate, qualitatively consistent with the numerical results of \citet{das2016alignment,hoang2018alignment,reissl2023mechanical}.
In the future we will determine the statistics of the translation-rotation coupling tensor $\ma B$  for 
random aggregates of rods or spherical beads, needed to determine the critical aggregate size where translation-rotation coupling dominates over thermal rotation in circumstellar accretion disks.

Translation-rotation coupling may become relevant for aggregate-aggregate collisions when the resulting rotation rates become large enough, potentially affecting collision outcomes. 
 Our results also suggest that shadowing and multiple molecular reflections between approaching aggregates may need to be accounted for in order to reliably determine the gas-mediated forces and torques acting on them.

\citet{capek2014rotation}~showed by numerical simulation  that the gas escaping from a comet can rotate irregularly shaped  particles, yielding
angular velocities $\omega \propto [a/(1{\rm mm})]^{0.12} v/a$
for particle diameters $2a$ ranging from 1\,mm to 10\,cm, where $v$ is the ejection velocity. For constant $v$, 
this results in the effective exponent $-0.88$  for the angular velocity as a function of aggregate size, as opposed to $-1$ derived above. We note that \citet{capek2014rotation} considered the limit of large Ma, which does not have a linear velocity scaling, and that $v$ in \v{C}apek's case is the final ejection velocity resulting from the coupled translational and rotational dynamics rather than the instantaneous velocity in the linear translation-rotation coupling.

 Forces and torques on satellites and spacecraft in free space are determined by molecular collisions in the free-molecular flow limit
 at large Mach numbers. Pilinski {\em et al.} \cite{pilinski2011drag} studied
 how shadowing and multiple reflections change the drag on satellites with non-convex shapes at large Ma. Our results highlight that shape symmetry has a strong effect on the translation-rotation coupling at small Ma. In order to parameterise the translation-rotation coupling, at small and large Ma, one should account for reflection and rotation symmetries of the object, as in the hydrodynamic limit \cite{sundberg2026fluid}.

Finally we remark that here we considered  free-molecular flow, for Kn$\to\infty$. In circumstellar accretion disks, the mean free path can range from millimeters to meters depending on the distance to the central star \cite{wilkinson2008stokes}. So for larger grains, Kn$^{-1}$-corrections are relevant. It remains an open question how the translation-rotation coupling for chiral aggregates changes as the Knudsen number changes from large to small values.

\section{Conclusions}  We computed the translation-rotation coupling of the simplest chiral aggregate particle, Kelvin's isotropic helicoid, in free-molecular flow at small Mach numbers. Since this aggregate particle is not convex (Fig.~\ref{fig:1}), incoming molecules can collide several times with different parts (rods) of the aggregate. We found that the details of the molecular collision dynamics has a significant effect on the translation-rotation coupling. If one neglects any interactions between the rods caused by the collision dynamics due to shadowing and multiple reflections, the translation-rotation coupling vanishes \cite{dietler2020chirality}. We accounted for the full collision dynamics by Monte-Carlo simulation and found that
the translation-rotation coupling is in general not zero, as allowed by symmetry~\cite{kelvin1871hydrokinetic,collins2021lord,sundberg2026fluid}.

Our Monte-Carlo results show that this coupling depends sensitively on particle shape and boundary conditions, and may even change sign as the details of the shape of the isotropic helicoid are varied. In particular, there are special isolated points where the coupling vanishes even though the full collision dynamics is accounted for. This shows that shadowing and multiple molecular reflections must be considered in order to consistently compute torques on dust-grain aggregates with non-convex, possibly chiral shapes in gas flow. 
Neglecting the resulting interactions causes not only quantitative but also qualitative differences regarding the translation-rotation coupling. 
\\

{\em Acknowledgments.}-
BM acknowledges support of VR grant 2026-04545, an EAISI visiting professorship at the Technical University of Eindhoven, and thanks F. Toschi for discussions.  KG was supported by VR grant 2023-03617. Claude was used to assist in editing the manuscript,  preparing the Figures, 
and checking the derivations and Monte-Carlo code.


%
\vfill\eject\newpage

\appendix
\begin{widetext}
\renewcommand{\theequation}{A\arabic{equation}}
\renewcommand{\thetable}{A\arabic{table}}
\renewcommand{\thefigure}{A\arabic{figure}}
\setcounter{equation}{0}
\setcounter{table}{0}
\setcounter{figure}{0}

\section{Isotropic helicoid constructed from 12 rods} \label{app:A}
The helicoid studied in this paper (Fig.~\ref{fig:1}) consists of 12 rods, each rod being a cylinder of radius $b$ and length $2a$ capped with two hemispheres of the same radius. The end points of the cylinder axes, which are also the centres of the hemispherical caps, lie on the faces of a cube of edge length $s = 12a/\sqrt{38}$ centred at the origin, four on each face (red, yellow, and blue).  In the Cartesian basis $\ve e_j$ aligned with the edges of the cube, the axis of one cylinder is determined by the points
\begin{equation}
\label{eq:rod}
\frac{s}{6}\,(1,2,3) \quad\text{and}\quad \frac{s}{6}\,(2,1,-3)\,.
\end{equation}
The axes of the other eleven rods are obtained from this one by the rotations that map the cube
onto itself. For $b/a < \sqrt{54/9139} \approx 0.0769$ the rods are disjoint, so the helicoid is an idealised arrangement of separate rods at fixed relative positions. For larger $b/a$ the rods overlap and form a single connected body.

\renewcommand{\theequation}{B\arabic{equation}}
\renewcommand{\thetable}{B\arabic{table}}
\renewcommand{\thefigure}{B\arabic{figure}}
\setcounter{equation}{0}
\setcounter{table}{0}
\setcounter{figure}{0}

\section{Monte-Carlo data and its fits in Fig.~\ref{fig:2}}
\label{app:B}
The solid lines in Fig.~\ref{fig:2} are weighted least-squares fits to the  Monte-Carlo data (markers) for disjoint rods, $1/100 \leq b/a \leq 1/14$, using
\begin{equation}\label{eq:fits}
    \frac{\operatorname{tr} \ma A}{\operatorname{tr} \ma A_\mathrm{ind}}
    = 1 + \frac{b}{a} \sum_{n=0}^5 \zeta_n \biggl( \frac{b}{a} \biggr)^{\!n}\quad\mbox{and}\quad
    \frac{\operatorname{tr} \ma B}{b\operatorname{tr} \ma A_\mathrm{ind}}
    = \sum_{n=0}^5 \xi_n \biggl( \frac{b}{a} \biggr)^{\!n},
\end{equation}
with the coefficients in Table~\ref{tab:fits}. Here $\ma A_{\rm ind}$ is the drag tensor~\eqref{eq:A_ind} that neglects interactions between the rods. For overlapping rods, $b/a > \sqrt{54/9139}$, no simple fit describes the data within their errors. The dashed lines in Fig.~\ref{fig:2} are cubic splines through the data points; the data themselves are listed in Table~\ref{tab:MC_overlap}. 

\begin{table*}
\caption{\label{tab:fits} Coefficients of the fits~(\ref{eq:fits}) to the Monte-Carlo results for disjoint rods (Fig.~\ref{fig:2}), valid for $1/100 \leq b/a \leq 1/14$.}
\footnotesize
\sisetup{group-digits=false}
\setlength{\tabcolsep}{3pt}
\begin{tabular}{@{}l
  S[table-format=-1.6] S[table-format=1.6] S[table-format=-1.5] S[table-format=-1.4] S[table-format=-1.5] S[table-format=-1.5]
  @{\hspace{2.2em}}
  S[table-format=-1.4] S[table-format=1.3] S[table-format=-2.3] S[table-format=-2.4] S[table-format=-2.4] S[table-format=-2.3]@{}}
\toprule
Reflection & {$\zeta_0$} & {$\zeta_1/10$} & {$\zeta_2/10^2$} & {$\zeta_3/10^3$} & {$\zeta_4/10^4$} & {$\zeta_5/10^5$} & {$10^2\xi_0$} & {$10\,\xi_1$} & {$\xi_2$} & {$\xi_3/10$} & {$\xi_4/10^2$} & {$\xi_5/10^3$} \\
\colrule
& \multicolumn{12}{c@{}}{\emph{Shadowing only}} \\
Specular & -3.795235 & 0.92962 & -0.44 & 0.764 & -0.807 & 0.37 & -0.987 & 2.211 & 0.38 & -9.84 & 14.61 & -7.37 \\
Diffuse & -3.87221 & 0.847229 & -0.286 & 0.375 & -0.3326 & 0.115 & 0.2142 & 0.191 & 1.728 & -7.2424 & 9.959 & -4.882 \\
\colrule
& \multicolumn{12}{c@{}}{\emph{All reflections}} \\
Specular & -3.37259 & 1.1309 & 0.076 & -0.6453 & 1.32477 & -0.62803 & -0.2673 & 2.344 & -10.695 & 28.267 & -34.489 & 14.04 \\
Diffuse & -5.373456 & 2.93047 & -1.17284 & 0.546 & -0.17143 & -0.1125 & -0.0022 & 0.911 & -4.685 & 12.544 & -16.1832 & 7.543 \\
\botrule
\end{tabular}
\end{table*}

\begin{table*}
\caption{\label{tab:MC_overlap} Monte-Carlo results for overlapping rods (Fig.~\ref{fig:2}). Numbers in parentheses are one standard error of the estimate.}
\sisetup{group-digits=false}
\setlength{\tabcolsep}{6pt}
\begin{tabular}{@{}r S[table-format=1.6(1)] S[table-format=1.7(2)] S[table-format=1.7(2)] S[table-format=1.7(2)] S[table-format=-2.3(2)] S[table-format=-1.3(1)] S[table-format=-1.3(1)] S[table-format=-1.4(2)]@{}}
\toprule
& \multicolumn{4}{c}{$\operatorname{tr} \ma A/\operatorname{tr}\ma A_{\rm ind}$} & \multicolumn{4}{c@{}}{$10^3 \operatorname{tr} \ma B/(b \operatorname{tr} \ma A_{\rm ind})$} \\
& \multicolumn{2}{c}{Shadowing only} & \multicolumn{2}{c}{All reflections} & \multicolumn{2}{c}{Shadowing only} & \multicolumn{2}{c@{}}{All reflections} \\
{$a/b$} & {Specular} & {Diffuse} & {Specular} & {Diffuse} & {Specular} & {Diffuse} & {Specular} & {Diffuse} \\
\colrule
13 & 0.755743(3) & 0.745810(2) & 0.8110838(18) & 0.7187480(14) & -3.973(16) & 2.668(8) & -2.197(9) & -0.032(5) \\
12 & 0.739695(3) & 0.728128(2) & 0.7994095(18) & 0.7025844(14) & -4.489(15) & 2.430(8) & -3.218(9) & -0.289(4) \\
11 & 0.721348(3) & 0.707974(2) & 0.7834303(18) & 0.6837909(13) & -5.354(13) & 1.930(7) & -4.040(8) & -0.488(4) \\
10 & 0.700086(3) & 0.684964(2) & 0.7636047(17) & 0.6621461(13) & -6.599(12) & 1.270(6) & -4.778(7) & -0.627(3) \\
9 & 0.675304(3) & 0.658635(2) & 0.7395011(16) & 0.6372532(12) & -8.054(10) & 0.487(5) & -5.323(6) & -0.699(3) \\
8 & 0.646324(3) & 0.628401(2) & 0.7102861(16) & 0.6087751(12) & -9.449(9) & -0.304(5) & -5.421(5) & -0.688(3) \\
7 & 0.612239(2) & 0.5933630(19) & 0.6753866(15) & 0.5760633(11) & -10.517(7) & -1.033(4) & -4.993(4) & -0.620(2) \\
6 & 0.571787(2) & 0.5522796(18) & 0.6336071(14) & 0.5380918(10) & -11.053(6) & -1.621(3) & -4.204(3) & -0.5100(18) \\
5 & 0.523177(2) & 0.5035278(16) & 0.5834524(13) & 0.4934865(9) & -11.022(5) & -2.063(2) & -3.072(3) & -0.3307(14) \\
\botrule
\end{tabular}
\end{table*}

 \renewcommand{\theequation}{C\arabic{equation}}
\renewcommand{\thetable}{C\arabic{table}}
\renewcommand{\thefigure}{
C\arabic{figure}}
\setcounter{equation}{0}
\setcounter{table}{0}
\setcounter{figure}{0}
\section{Symmetry analysis}
\label{app:C} 
In this Appendix we show 
that force and torque on an isotropic helicoid can have anisotropic terms to third order in the particle velocity
$\ve v$. 
To find the force and torque on a particle with proper polyhedral rotation symmetry, we start from an ansatz for the force of the form
\begin{align}
	\ve F= \ma P^{(2)}\cdot\ve v
	+ \ma P^{(3)} : (\ve v \otimes \ve v)
	+ \ma P^{(4)}
    \mathrel{\vcenter{\normalbaselines\baselineskip=\dimexpr\fontcharht\textfont0`:-\fontcharht\textfont0`.\relax\hbox{.}\hbox{.}\hbox{.}}}
    (\ve v \otimes \ve v \otimes \ve v)\,.
\end{align}
Here $\ma P^{(i)}$ are tensors of rank $i$ that do not depend on $\ve v$ and are symmetric in their last $i-1$ indices, and the dots represent contractions of the last $i-1$ indices. This form arises, for example, as the Taylor expansion of the force to third order in $\ve v$.

We make an ansatz for the most general such tensors, constructed by tensor products of the particle orientation vectors $\ve e_1$, $\ve e_2$, and $\ve e_3$, forming a complete orthonormal basis attached to the symmetry center of the particle.
We consider particles  with proper tetrahedral $T$, octahedral $O$, and with icosahedral $I$ symmetry.
The first group ($T$) can be represented by a chiral tetrahedron, with the orientation vectors aligned with the three mutually perpendicular $C_2$ axes, each connecting the midpoints of two opposite edges.
The second group ($O$) can be represented with a chiral cube (Fig.~\ref{fig:1}), with the orientation vectors aligned with the three mutually perpendicular $C_4$ axes, each passing through the centers of opposite cube faces.
Finally, the group $I$ can be represented by a chiral dodecahedron, with orientation vectors aligned with three mutually perpendicular axes among the fifteen $C_2$ axes, each passing through the midpoints of two opposite edges.

We constrain the 
elements of the tensors $\ma P^{(i)}$ by rotating the particle orientation vectors with fixed particle velocity. Under proper rotational symmetry operations $\ma R$, the physical particle configuration and thus the force remain unchanged
\begin{align}
\label{eq:sym}\ve F(\ve v,\ma R\ve e_1,\ma R\ve e_2,\ma R\ve e_3)=\ve F(\ve v,\ve e_1,\ve e_2,\ve e_3)\,.
\end{align}
Since the vector $\ve F$ transforms covariantly under general simultaneous rotations of all vectors $\ve v$, and $\ve e_i$, this condition is equivalent to requiring covariance of $\ve F$ under rotation of the particle velocity $  \ve v$: 
$\ve F(\ma R\ve v,\ve e_1,\ve e_2,\ve e_3)=\ma R\ve F(\ve v,\ve e_1,\ve e_2,\ve e_3)$, 
see Refs.~\cite{fries2017angular,sundberg2026fluid}. The symmetry relation (\ref{eq:sym}) 
implies the most general form of the force consistent with tetrahedral shape symmetry $T$: 
\begin{subequations}
\begin{align}
\ve F^{(T)}&=a_1\ve v+a_2\ve h+a_3v^2\ve v+a_4\ve k+a_5(\ve v\times\ve h)\,,\\
\ve h&=v_3v_2\ve e_1+v_1v_3\ve e_2+v_2v_1\ve e_3\mbox\,,\\
\ve k&=v_1^3\ve e_1+v_2^3\ve e_2+v_3^3\ve e_3\,,
\end{align}
\end{subequations}
where $v_i = \ve v \cdot \ve e_i$. 
 The octahedral symmetry $O$ imposes additional constraints, forcing the terms proportional to $\ve h$ and $\ve v\times\ve h$ to zero:
\begin{align}
\begin{split}	
\label{eq:octahedralF}
\ve F^{(O)}=a_1\ve v+a_3v^2\ve v+a_4\ve k\,.
\end{split}
\end{align}
Finally, for icosahedral symmetry $I$, the symmetry further constrains the force, making it isotropic to third order in~$|\ve v|$,
\begin{align}
\begin{split}	
\ve F^{(I)}=a_1\ve v+a_3|\ve v|^2\ve v\,.
\end{split}
\end{align}
Since all symmetry operations are proper rotations, the torque has the same structure as the force for each of the cases above, but with different coefficients $a_i\to b_i$. 
This symmetry argument  explains the form of third-order contributions~\eqref{eq:order3} to the force and torque acting on the octahedral isotropic helicoid of Fig.~\ref{fig:1} (approximation of non-interacting rods): it is exactly that of~\eqref{eq:octahedralF}.

\renewcommand{\theequation}{D\arabic{equation}}
\renewcommand{\thetable}{D\arabic{table}}
\renewcommand{\thefigure}{D\arabic{figure}}
\setcounter{equation}{0}
\setcounter{table}{0}
\setcounter{figure}{0}

\section{Isotropy test}
\label{app:D}

To demonstrate that the tensors $\ma A$ and $\ma B$ obtained numerically are indeed isotropic, we study their traceless parts $\maA$ and $\maB$:
\begin{equation}\label{eq:traceless}
    \maA = \ma A - \tfrac{1}{3} (\operatorname{tr} \ma A)\, \ma I, \qquad
    \maB = \ma B - \tfrac{1}{3} (\operatorname{tr} \ma B)\, \ma I.
\end{equation}
For exactly isotropic tensors, 
$\maA$ and $\maB$ vanish identically, and so do their Frobenius norms, $\| \maA \| = 0$ and $\| \maB \| = 0$. For our Monte-Carlo data, we compare the norm of the traceless part with the norm of the isotropic part. To this end, Fig.~\ref{fig:3} shows the ratios of the squared norms, $3 \| \maA \|^2 / (\operatorname{tr} \ma A)^2$ and $3 \| \maB \|^2 / (\operatorname{tr} \ma B)^2$. For both $\| \maA \|^2$ and $(\operatorname{tr} \ma A)^2$ we use unbiased estimators (and similarly for $\ma B$). Namely, if $\langle \ma A \rangle$ is the Monte-Carlo average and $\delta \ma A$ its statistical error, then the estimators are
\begin{equation}\label{eq:unbiased}
    \| \langle \maA \rangle \|^2 - \langle \| \delta \maA \|^2 \rangle
    \quad\mbox{and}\quad
    (\operatorname{tr} \langle \ma A \rangle)^2 - \langle (\operatorname{tr} \delta \ma A)^2 \rangle .
\end{equation}
An estimator is called unbiased if its average equals the true value. If the true value of $\| \maA \|^2$ vanishes, the unbiased estimator has zero average and can be positive or negative, even though the squared norm itself is non-negative. Figure~\ref{fig:3} shows that the ratio is indeed small for $\ma A$, of order $10^{-11}$. For the translation-rotation coupling tensor the ratio is larger, and grows towards thinner rods and near the sign changes of $\operatorname{tr} \ma B$. This reflects only the statistical error: where the coupling is weak, the error of $\ma B$ is not negligible compared with $\operatorname{tr} \ma B$. In both cases, the ratios scatter around zero with both signs, which indicates that $\ma A$ and $\ma B$ are isotropic within the statistical error.

\begin{figure*}[t]
\begin{overpic}[width=\textwidth]{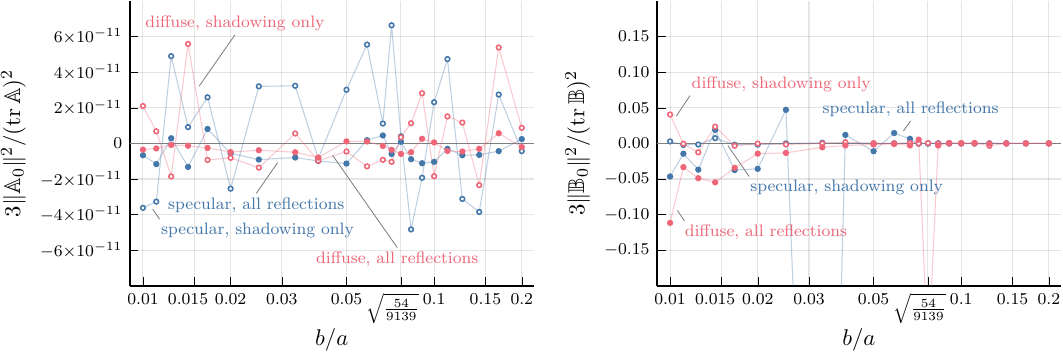}
\end{overpic}
\caption{\label{fig:3}
Isotropy test for the drag tensor $\ma A$ (a) and the coupling tensor $\ma B$ (b): ratio of the squared norm of the traceless part,~Eq.~\eqref{eq:traceless}, to that of the isotropic part, computed with the unbiased estimators~(\ref{eq:unbiased}), as a function of the aspect ratio $b/a$. Symbols as in Fig.~\ref{fig:2}.}
\end{figure*}

\end{widetext}

\end{document}